\documentclass[trackchanges]{aastex701}

\usepackage{verbatim}
\usepackage{hyperref}

\begin{document}

\title{SN2024kth, a fast-evolving suspected Type Ib/Ibn supernova}

\author[orcid=0009-0006-0726-1328,gname=Zoë, sname=McGrath]{Zoë McGrath}
\affiliation{Astrophysics Research Institute, Liverpool John Moores
University, 146 Brownlow Hill, Liverpool L3 5RF, UK}
\email[show]{arizmcgr@ljmu.ac.uk}

\author[orcid=0000-0001-8472-1996,gname=D. A, sname=Perley]{Daniel A. Perley} 
\affiliation{Astrophysics Research Institute, Liverpool John Moores
University, 146 Brownlow Hill, Liverpool L3 5RF, UK}
\email{d.a.perley@ljmu.ac.uk}

\author[0000-0002-9017-3567,sname=Anna,gname=Ho]{Anna Y. Q. Ho}
\affiliation{Department of Astronomy, Cornell University, Ithaca, NY 14853,
USA}
\email{ayh24@cornell.edu}

\author[orcid=0000-0002-3884-5637, gname=Anjasha, sname=Gangopadhyay]{Anjasha Gangopadhyay}
\affiliation{The Oskar Klein Centre, Department of Astronomy, Stockholm University, Albanova University Center, SE 106 91 Stockholm, Sweden}
\email{anjasha.gangopadhyay@astro.su.se}

\author[orcid=0000-0003-1546-6615,gname=Jesper,sname=Sollerman]{Jesper Sollerman}
\affiliation{The Oskar Klein Centre, Department of Astronomy, Stockholm University, Albanova University Center, SE 106 91 Stockholm, Sweden}
\email{jesper@astro.su.se}

\author[orcid=0009-0008-2714-2507, gname=Aleksandra ,sname=Bochenek]{Aleksandra Bochenek}
\affiliation{Astrophysics Research Institute, Liverpool John Moores
University, 146 Brownlow Hill, Liverpool L3 5RF, UK}
\email{a.m.bochenek@2023.ljmu.ac.uk}

\author[0000-0001-9152-6224]{Tracy X. Chen}
\affiliation{IPAC, California Institute of Technology, 1200 E. California Blvd, Pasadena, CA 91125, USA}
\email{xchen@ipac.caltech.edu}

\author[0000-0002-8262-2924]{Michael W. Coughlin}
\affiliation{School of Physics and Astronomy, University of Minnesota,
Minneapolis, MN 55455, USA}
\email{cough052@umn.edu}

\author[0000-0001-5668-3507]{Steven L. Groom}
\affiliation{IPAC, California Institute of Technology, 1200 E. California
             Blvd, Pasadena, CA 91125, USA}
\email{sgroom@ipac.caltech.edu}

\author[orcid=0000-0002-0129-806X, gname=K-Ryan, sname=Hinds]{K-Ryan Hinds}
\affiliation{Division of Physics, Mathematics and Astronomy, California Institute of Technology, Pasadena, CA 91125, USA}
\email{khinds@caltech.edu} 

\author[orcid=0000-0002-7778-3117, gname=Rahul ,sname=Jayaraman]{Rahul Jayaraman}
\affiliation{Department of Astronomy, Cornell University, Ithaca, NY 14853,
USA}
\email{rj438@cornell.edu} 

\author[0000-0002-5619-4938, gname=Mansi, sname=Kasliwal]{Mansi Kasliwal}
\affiliation{Division of Physics, Mathematics and Astronomy, California Institute of Technology, Pasadena, CA 91125, USA}
\email{mansi@astro.caltech.edu}

\author[orcid=0000-0002-1132-1366,gname=Hanindyo,sname=Kuncarayakti]{Hanindyo Kuncarayakti}
\affiliation{Tuorla Observatory, Department of Physics and Astronomy, University of Turku, FI-20014 Turku, Finland}
\affiliation{Finnish Centre for Astronomy with ESO (FINCA), FI-20014 University of Turku, Finland.}
\email{hankun@utu.fi}

\author[orcid=0000-0003-2611-7269,gname=Keiichi,sname=Maeda]{Keiichi Maeda}
\affiliation{Department of Astronomy, Kyoto University, Kitashirakawa-Oiwake-cho, Sakyo-ku, Kyoto 606-8502, Japan}
\email{keiichi.maeda@kusastro.kyoto-u.ac.jp}

\author[0000-0003-2242-0244]{Ashish~A.~Mahabal}
\affiliation{Division of Physics, Mathematics and Astronomy, California Institute of Technology, Pasadena, CA 91125, USA}
\email{aam@astro.caltech.edu}

\author[0000-0002-0387-370X]{Reed Riddle}
\affiliation{Caltech Optical Observatories, Caltech, Pasadena, CA, USA}
\email{riddle@caltech.edu}

\author[orcid=0000-0003-0733-2916, gname=Jacob L. ,sname=Wise]{Jacob L. Wise}
\affiliation{Astrophysics Research Institute, Liverpool John Moores
University, 146 Brownlow Hill, Liverpool L3 5RF, UK}
\email{arijwise@ljmu.ac.uk}



\begin{abstract}

We report on follow-up observations of SN2024kth, a fast-evolving transient identified in the Zwicky Transient Facility (ZTF) data stream. We find its redshift to be $z = 0.0672$, and its peak $g$-band absolute magnitude to be $M_g \simeq -19.0$ mag. It rose to peak and faded to half maximum in $\sim 6$ days, and was blue at peak ($g-r \sim -0.3$ mag) but quickly became redder post-peak. Spectroscopic follow-up revealed a P-Cygni He\,I\,$\lambda$5876 feature. We conclude that it is either a fast Type Ib or Type Ibn supernova. This event highlights the importance of rapid spectral follow-up to eliminate false positives which could contaminate LFBOT samples and affect rate calculations. 
\end{abstract}


\section{Observations}

Fast blue optical transients (FBOTs) are an empirical transient class mostly composed of fast members of core-collapse supernova (SN) classes \citep{ho2023search}. However, luminous FBOTs (LFBOTs) are a subset which show characteristics which demarcate them from SNe, such as exceptional brightness ($M_g \lesssim - 20$), persistent blue colours, featureless spectra until late times and luminous radio/X-ray emission (\citealt{ho2026cows}).\\

SN2024kth was detected first by ZTF \citep{bellm2019zwicky} on 2024 June 9th \citep{2024TNSTR1859....1S}. It was flagged as an LFBOT candidate by a custom pipeline as it rose over 2 mag in a day and was blue ($g-r \simeq -0.3$; \citealt{ho2023search}). Similar considerations led \cite{fulton20262024qfm} to independently identify and present it as an LFBOT candidate. \\

    We followed up using the SED machine (SEDM; \citealt{blagorodnova2018sed, rigault2019fully}), IO:O (\citealt{steele2004liverpool}), the Double Spectrograph (DBSP; \citealt{oke1982efficient}) and Gemini-North Multi-Object Spectrograph (GMOS; \citealt {hook2004gemini}). The photometry includes nine epochs from ZTF between $-2.37$ d \footnote{Phases are reported in the rest frame relative to the peak time calculated via a spline fit to the $g$-band data ($t_{\text{peak}} =$ MJD $ 60471.87$).} and $ 5.08$ d, three epochs from IO:O at $8.47, 11.28$ and $13.18$ d and one epoch from SEDM at $0.32$ d. Spectra were taken by SEDM at $0.29$ d, DBSP at $ 4.22$ d and $26.64$ d, and GMOS at $8.87$ d.

\begin{figure}[ht!]
\includegraphics[width=\textwidth]{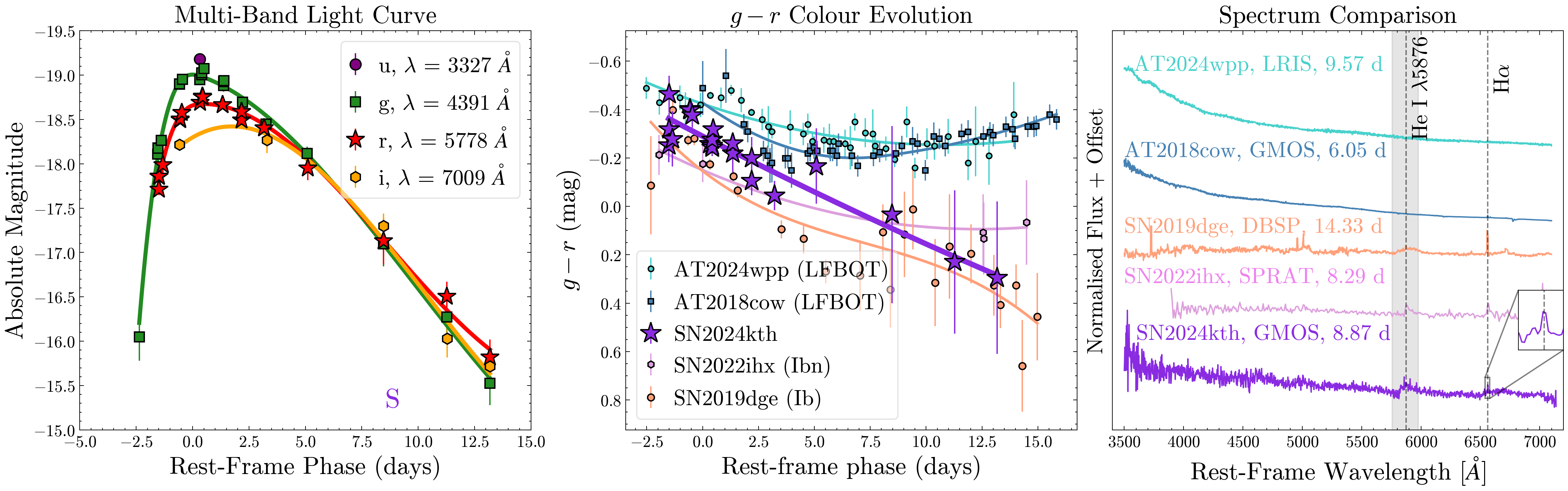}
\caption{Left: the multi-band optical light curve, with each band fit by a spline. The rest-frame central wavelengths are noted in the legend. The S marks the GMOS spectrum epoch. Middle: the colour evolution compared to two LFBOTs (AT2018cow, AT2024wpp) and two FBOTs: an SN Ib (SN2019dge), and an SN Ibn (SN2022ihx). Right: the GMOS spectrum taken at $8.87 $ d with comparison spectra at similar epochs.
\label{fig1}}
\end{figure}

\section{Analysis \& Discussion}
\label{section4}
Figure {\ref{fig1}} shows the data collected for SN2024kth. A  $2.5\log_{10}(1+z)$ k-correction and a Galactic extinction correction were applied using dust maps from \cite{schlafly2011measuring} and extinction law from \cite{fitzpatrick1999correcting}. We assume H$_0 = 67.77$ km s$^{-1}$ Mpc$^{-1}$, $\Omega_{\Lambda} = 0.69$ and $\Omega_{M} = 0.31$ \citep{planck2020planck}.  Only the GMOS spectrum is shown in Figure \ref{fig1} for clarity. Four other objects are included for comparison: the LFBOTs AT2018cow \citep{prentice2018cow} and AT2024wpp \citep{lebaron2026most}, and two FBOTs: an SN Ib, SN2019dge \citep{yao2020sn2019dge} and an SN Ibn, SN2022ihx \citep{pellegrino2022global}.\\

We determine the redshift of SN 2024kth to be $z = 0.0672$ from host H$\alpha$ lines in the GMOS spectrum. The peak absolute magnitude at the shifted $g$-band for SN2024kth was $M_{\lambda 4391 } \simeq -19.0$. This is $ \simeq 1.9$ and $\simeq 2.8$ mag fainter than AT2018cow and AT2024wpp at peak respectively, and $\simeq 1.1$ and $\simeq 2.5$ mag brighter than SN 2022ihx and SN2019dge at peak respectively. The colour evolution of SN2024kth is most similar to SN2019dge -- initially blue but reddening significantly after peak ($g-r \simeq 0.3$ mag at the final epoch), unlike LFBOTs' persistent blue colours. SN2024kth rose to peak in $\simeq 2.6$ days and faded to half maximum in $\simeq 3.6$ days, comparable to LFBOTs \citep{sevilla2026multiwavelength} and fast SNe Ibn \citep{ho2023search}. While some SNe Ib show similarly fast rise times, their decline times are consistently longer than  SN2024kth \citep{yao2020sn2019dge}. \\

The GMOS spectrum for SN2024kth shows a narrow He\,I\,$\lambda$5876 P-Cygni feature, with an absorption trough of width $\sim 4000$ km s$^{-1}$. This feature is associated with SNe Ib/Ibn \citep{ho2023search, farias2026characterization}, though the trough width falls between those typical of SNe Ibn ($ \lesssim 2000 $ km s$^{-1}$; \citealt{pastorello2016}) and SNe Ib ($> 5000-6000$ km s$^{-1}$; \citealt{yao2020sn2019dge}). Of the other three spectra not featured on Figure \ref{fig1}, which are uploaded to WISeREP \citep{yaron2012wiserep}, the SEDM spectrum and first DBSP spectrum are dominated by a blue continuum, while the second DBSP spectrum shows a redder continuum. Host H$\alpha$ is visible in both DBSP spectra and the P-Cygni He\,I\,$\lambda$5876 feature is visible in the first DBSP spectrum and SEDM spectrum.\\

 The fainter peak magnitude, fast colour evolution and He\,I\,$\lambda$5876 P-Cygni feature effectively rule SN2024kth out as an LFBOT but are suggestive of an SN Ib/Ibn. The fast colour evolution is more indicative of an SN Ib but the fast evolution and brighter peak magnitude matche closer to an SN Ibn. We therefore posit that SN2024kth is an intermediate object between an SN Ib and an SN Ibn, whose fast evolution qualifies it as an FBOT but not an LFBOT. 

\section*{Acknowledgements}
Based on observations obtained with the Samuel Oschin Telescope 48-inch and the 60-inch Telescope at the Palomar Observatory as part of the Zwicky Transient Facility project. ZTF is supported by NSF under Grant No. AST-2034437 and a collaboration including Caltech, IPAC, Stockholm University, University of Maryland, UC Berkeley, UW Milwaukee, University of Warwick, Ruhr University Bochum, Cornell University, Northwestern University and Drexel University. Operations are conducted by COO, IPAC, and U Washington. \\

The Gemini-North observations (S24A-044, GN-2024A-Q-102) were carried out under the Subaru-Gemini time exchange program, operated by NAOJ. We are grateful for the opportunity to observe from Maunakea, which has cultural  significance in Hawaii.\\

H.K. was funded by the Research Council of Finland projects 358691 and 358692. M.W.C. acknowledges support from NSF with grant numbers PHY-2117997, PHY-2409481, and OAC-2609004.\\

No AI was used by the authors in the preparation of this manuscript.

\bibliography{SN2024kth}{}
\bibliographystyle{aasjournalv7}

\end{document}